\documentclass[aps,10pt,onecolumn,notitlepage,superscriptaddress,nofootinbib,showkeys,showpacs,longbibliography]{revtex4-2}
\usepackage{graphicx}
\usepackage{amsmath,amssymb,bm}
\usepackage[hidelinks]{hyperref}
\newcommand{\scheme}[1]{\texttt{#1}}
\hypersetup{%
  pdftitle={The Mechanical Signature of Energetic Frustration in Proteins},
  pdfauthor={Yuxiang Zheng et al.}
}

\begin{document}

\title{The Mechanical Signature of Energetic Frustration in Proteins}

\author{Yuxiang Zheng}
\affiliation{Department of Physics, Hong Kong Baptist University, 224 Waterloo Road, Kowloon Tong, Hong Kong SAR, China}

\author{Yang-Yang Zhang}
\affiliation{School of Physics, National Laboratory of Solid State Microstructure, and Collaborative Innovation Center of Advanced Microstructures, Nanjing University, Nanjing 210093, China}
\affiliation{WPI Premium Research Institute for Human Metaverse Medicine (WPI-PRIMe), The University of Osaka, Osaka 565-0871, Japan}

\author{Haoda Ren}
\affiliation{Department of Physics, Hong Kong Baptist University, 224 Waterloo Road, Kowloon Tong, Hong Kong SAR, China}

\author{Jian Wang}
\affiliation{College of Civil Engineering and Architecture, Zhejiang University, Hangzhou, 310058, China}

\author{Guannan Wang}
\affiliation{College of Civil Engineering and Architecture, Zhejiang University, Hangzhou, 310058, China}

\author{Weitong Ren}
\email{weitong.ren@ucas.ac.cn}
\affiliation{Wenzhou Key Laboratory of Bioactive Materials, Wenzhou Institute, University of Chinese Academy of Sciences, Wenzhou, Zhejiang 325000, China}

\author{Wenfei Li}
\affiliation{School of Physics, National Laboratory of Solid State Microstructure, and Collaborative Innovation Center of Advanced Microstructures, Nanjing University, Nanjing 210093, China}
\affiliation{Department of Cardiology, Cardiovascular Disease Center, Jiangsu Key Laboratory for Cardiovascular Information and Health Engineering Medicine, Nanjing Drum Tower Hospital, Medical School, Nanjing University, Nanjing 210093, China}

\author{Qian-Yuan Tang}
\email{tangqy@hkbu.edu.hk}
\affiliation{Department of Physics, Hong Kong Baptist University, 224 Waterloo Road, Kowloon Tong, Hong Kong SAR, China}

\begin{abstract}
Energetic frustration characterizes locally competing interactions in proteins and is commonly quantified by comparing native contacts with energetic decoys. We show that it leaves a mechanical signature in the native fold, even in a network of identical springs without amino-acid-specific energies. An extended-contact elastic network separates low-frequency motions shared across nearby contact configurations from the internal response, defining an elastic mismatch covariance through a single normal-mode calculation. In modular proteins, the shared modes dominate the covariance and mask this signature. Across more than 1000 protein structures, elastic mismatch tracks atomistic frustration beyond local packing. Protein language and inverse-folding models recover related frustration trends from statistical pseudo-energies, while elastic mismatch retains the strongest packing-adjusted association. These findings connect local energetic competition to the hierarchical mechanics of the native fold and provide an efficient structural route to probing frustration.
\end{abstract}


\maketitle

Local energetic frustration describes native interactions that are less favorable than competing alternatives. It helps explain how proteins stabilize their folds while retaining local energetic conflicts for allostery, catalysis and other functions. Frustration has been mapped to enzyme active sites and allosteric proteins and linked to physiological function and molecular medicine~\cite{Bryngelson1987,Ferreiro2007,Ferreiro2011,Ferreiro2014,Freiberger2019,Parra2025,Galpern2026}. Its patterns can also be conserved across protein families, indicating evolutionary organization~\cite{Freiberger2023,Parra2024}. Mapping frustration therefore identifies interactions that connect fold stability to function. Atomistic methods compare native contact energies with sequence- or structure-based decoys~\cite{Jenik2012,Parra2016,Chen2020Frustratometer}, requiring repeated energy evaluations.

The native fold also defines a mechanical network: contacts transmit local deformations across the structure. Elastic-network and evolvable-matter models connect this architecture to allosteric response, sequence evolution and genotype-to-phenotype mapping~\cite{Hemery2015,Mitchell2016,Tlusty2017,Rocks2017,Yan2017,Dutta2018,Eckmann2019}. Network modularity quantifies densely connected units linked by sparser contacts~\cite{Newman2006,vonLuxburg2007}. Contact topology supports long-range dynamical correlations and low-dimensional motions associated with evolutionary structural variation~\cite{TangKaneko2020,TangKaneko2021}, and can organize ATP-dependent conformational dynamics~\cite{XuChu2025Contacts}. These findings suggest that native geometry carries dynamical and evolutionary constraints, but whether it retains local energetic frustration remains unknown.

Low-frequency normal modes capture collective motions of structural units and, because their covariance contributions are weighted by inverse eigenvalue, dominate residue correlations and may mask local couplings across nearby contact configurations~\cite{Tirion1996,Tama2001,Nicolay2006,Zheng2006}. Higher-mode correlations can reveal determinants beyond native topology~\cite{LezonBahar2010}, while residual frustration has been linked to correlated motions, electron-transfer reorganization and catalysis~\cite{Fuglestad2013,Chen2022Azurin,ParraFerreiro2025}. Frustration-guided sequence sampling further identifies alternative conformations and allosteric motions~\cite{Guan2024FrustrationAF2}. A useful mechanical measure must therefore separate shared collective motions from the internal response.

Here we ask whether native geometry alone can expose local energetic frustration. We construct an extended-contact Gaussian network that covers contacts across nearby structural configurations and define an elastic mismatch covariance by removing shared low-frequency modes from the resolved response. We show that network modularity indicates when this separation is important. Across 1430 proteins, elastic mismatch tracks atomistic frustration at contact and residue levels and retains an association after controlling for packing. Protein language and inverse-folding models recover related trends from statistical pseudo-energies, but show weaker packing-adjusted associations. Obtained from the native contact network and a normal-mode decomposition, the mechanical measure avoids repeated atomistic decoy-energy evaluations. This establishes a link between energetic competition and native-fold mechanics and provides an efficient structural probe of frustration.

\begin{figure}[tb]
\centering\includegraphics[width=0.60\textwidth]{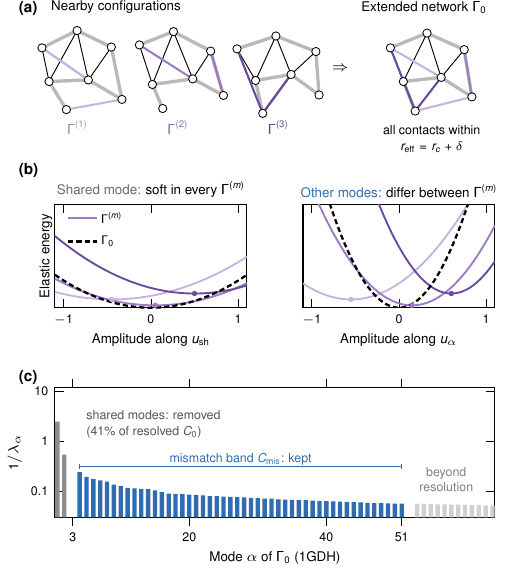}
\caption{Extended-contact network and shared soft modes across nearby configurations. (a) The extended network $\Gamma_0$ is the union of contacts across nearby configurations. Grey lines show backbone connectivity, black edges denote contacts common to the configurations, and purple shades distinguish configuration-specific contacts; the colors are schematic and do not represent different spring strengths. (b) Purple curves correspond to the configurations in (a), and the dashed curve to $\Gamma_0$. Along a shared soft direction, all configurations remain compliant, whereas along another direction their elastic costs differ. (c) Mode contributions $1/\lambda_\alpha$ to the covariance of the NAD-dependent D-glycerate dehydrogenase subunit (PDB: 1GDH): shared modes (grey) are removed, the resolved mismatch band (blue) is retained, and modes beyond the selected range are shown in light grey.}
\label{fig:schematic}
\end{figure}

\textit{Shared modes and elastic mismatch.---}
We describe the native fold with the Gaussian network model (GNM)~\cite{Bahar1997,Haliloglu1997}, in which residues are C$_\alpha$ nodes joined by identical harmonic springs of strength $\gamma$ whenever they lie within a cutoff $r_c$. The Kirchhoff matrix $\Gamma(r_c)$ then defines the elastic energy $\mathcal H(x)=\frac{\gamma}{2}x^\top\Gamma(r_c)x$ of a residue displacement field $x$. A decoy-like local alternative changes which contacts are formed. If residue-pair distances vary by at most $\delta$, every contact of such a configuration is contained in the extended-contact network of the native structure,
\begin{equation}
\Gamma_0=\Gamma(r_c+\delta),
\label{eq:extended}
\end{equation}
whose contact set therefore contains the contacts of these local alternatives [Fig.~\ref{fig:schematic}(a)]. In crystallographic ensembles of the same protein bound to different ligands, $\Gamma_0$ contains essentially all contacts across the ensemble (\hyperref[sec:supplement]{Supplemental Material}). Because every additional contact adds a positive-semidefinite term,
\begin{equation}
u^\top\Gamma^{(m)}(r_c)\,u\leq u^\top\Gamma_0\,u
\label{eq:energy_bound}
\end{equation}
for each nearby configuration $m$ and every displacement $u$.

Equation~(\ref{eq:energy_bound}) is the basis of the construction. Because $\Gamma_0$ contains the contacts of every nearby configuration, a direction that is soft in $\Gamma_0$ remains soft in each configuration [Fig.~\ref{fig:schematic}(b), left]. Their energy profiles are all shallow along this shared direction, even when their minima differ. In a modular fold, residues within each unit move nearly together, leaving internal contacts little deformed, while weaker interunit connections accommodate their relative motion~\cite{Chung1997,Newman2006,vonLuxburg2007}. Native contact topology supports long-range dynamical correlations~\cite{TangKaneko2020}, and dominant low-dimensional motions constrain mutation-induced structural variation~\cite{TangKaneko2021}. Local contact changes can thus preserve shared collective motions while reorganizing internal mechanical couplings [Fig.~\ref{fig:schematic}(b), right].

Writing $\Gamma_0u_\alpha=\lambda_\alpha u_\alpha$ with $0=\lambda_1<\lambda_2\leq\cdots\leq\lambda_N$, we identify the lowest $q$ nonzero modes as the shared motions. If each unit retains its internal stiffness across nearby configurations, compliant interunit motion remains separated from internal deformation, keeping these modes in the low-frequency subspaces of the individual configurations (\hyperref[sec:supplement]{Supplemental Material}). This separation is supported by modular folds [Fig.~\ref{fig:schematic}(c)], whereas compact single-domain proteins generally have a more continuous low-frequency spectrum.

The covariance of the extended network, $C_0=\Gamma_0^+=\sum_{\alpha\geq2}\lambda_\alpha^{-1}u_\alpha u_\alpha^\top$ (in units of $k_BT/\gamma$), is dominated by the shared modes; in 1GDH, two modes carry 41\% of its resolved part [Fig.~\ref{fig:schematic}(c)]. Equipartition nevertheless gives every mode the same mean elastic energy and the same total contact deformation (\hyperref[sec:supplement]{Supplemental Material}). The large covariance contribution of shared modes therefore reflects their displacement amplitudes, not a greater share of contact deformation. The bound motivates retaining the low-frequency part of the spectrum; the stiffest modes, however, can be sensitive to additional contacts absent from individual configurations. We therefore retain the first $K$ nonzero modes as the mechanically resolved spectrum and define the elastic mismatch covariance outside the shared subspace,
\begin{equation}
C_{\mathrm{mis}}=\sum_{\alpha=q+2}^{K+1}\frac{1}{\lambda_\alpha}u_\alpha u_\alpha^\top .
\label{eq:mismatch}
\end{equation}
For 1GDH, Fig.~\ref{fig:schematic}(c) shows the shared modes (grey), the retained mismatch band (blue), and modes beyond the selected resolution (light grey). Mechanically, $C_{\mathrm{mis}}/\gamma$ is the susceptibility of the resolved degrees of freedom when the shared collective coordinates are held fixed (\hyperref[sec:supplement]{Supplemental Material}). It captures internal couplings that require deformation beyond the motions shared across nearby configurations; we therefore expect frustrated contacts to exhibit strong couplings through $C_{\mathrm{mis}}$.

\begin{figure}[t]
\centering\includegraphics[width=\textwidth]{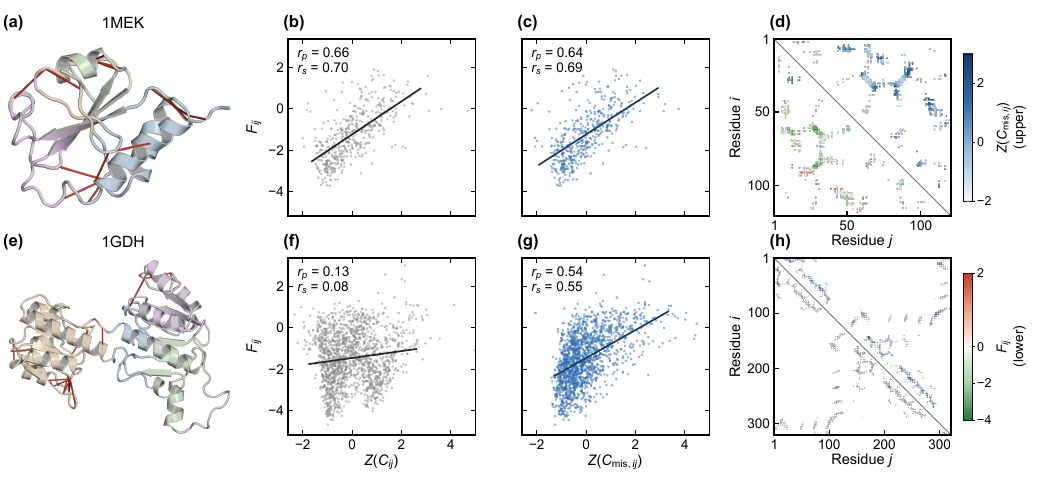}
\caption{Shared-mode removal reveals frustration-associated correlations in a modular enzyme but has little effect in a compact domain. The N-terminal thioredoxin-like domain of human protein disulfide isomerase (PDB: 1MEK; \cite{Kemmink1996}) is shown in (a)--(d), and the modular NAD-dependent D-glycerate dehydrogenase subunit (PDB: 1GDH; \cite{Goldberg1994}) in (e)--(h). (a),(e) Cartoon representations of the protein structures; red rods mark highly frustrated contacts ($F_{ij}\geq1$). Larger $F_{ij}$ indicates greater frustration. (b),(f) $F_{ij}$ versus the Z-scored full covariance. (c),(g) $F_{ij}$ versus the Z-scored mismatch covariance ($q=2$). (d),(h) $Z(C_{\mathrm{mis},ij})$ (upper triangle) and $F_{ij}$ (lower triangle) on native contacts.}
\label{fig:cases}
\end{figure}

\textit{A mechanical signature of energetic frustration.---}
We quantify the residual coupling of a native contact by $M_{ij}^{\mathrm{con}}=C_{\mathrm{mis},ij}$, the cross-response of residues $i$ and $j$ through the remaining degrees of freedom.

We compare this score with the atomistic local-frustration annotations of Chen et al.~\cite{Chen2020Frustratometer}, whose decoys are generated by sequence shuffling and side-chain repacking on the fixed native backbone. Following the Frustratometer approach~\cite{Ferreiro2007,Jenik2012,Parra2016}, the index is defined as the Z-score of the native contact energy $E^{N}_{ij}$ relative to its decoy distribution, $F_{ij}=(E^{N}_{ij}-\langle E^{D}_{ij}\rangle)/\sigma^{D}_{ij}$. Larger $F_{ij}$ indicates greater frustration, with a sign convention opposite to that of the coarse-grained Frustratometer. Unless specified otherwise, we use $r_{\mathrm{eff}}=12$~\AA{} and $K=50$ (Fig.~\ref{fig:Sparam}). The network modularity $Q$ of $\Gamma_0$, evaluated with Louvain community detection~\cite{Newman2006,Blondel2008}, closely tracks the spectral weight of the two lowest modes [Figs.~\ref{fig:Sburial}(a) and \ref{fig:Sburial}(b)]. We use $Q$ as a structural indicator of the separation, removing $q=2$ modes at or above the empirical threshold $Q^\ast=0.51$ and none otherwise. We quantify the association by the Pearson ($r_p$) and Spearman ($r_s$) correlations over the native contacts of each protein.

Two structures from the Protein Data Bank (PDB)~\cite{Berman2000} illustrate the effect (Fig.~\ref{fig:cases}). The compact protein-disulfide-isomerase domain (1MEK) has no well-separated module [$Q=0.42$, Fig.~\ref{fig:cases}(a)], whereas the two-domain D-glycerate dehydrogenase subunit (1GDH) is modular [$Q=0.56$, Fig.~\ref{fig:cases}(e)]; in both, highly frustrated contacts (red rods) are scattered across the fold. In 1MEK, the full covariance already tracks frustration closely: the native contacts follow a clear positive trend [$r_p=0.66$, Fig.~\ref{fig:cases}(b)], and removing the two lowest modes changes little [$r_p=0.64$, Fig.~\ref{fig:cases}(c)]. In 1GDH, the full covariance is dominated by the relative motion of the two domains, and the scatter shows almost no trend [$r_p=0.13$, Fig.~\ref{fig:cases}(f)]. Removing the two shared modes turns it into a clear positive trend [$r_p=0.54$, Fig.~\ref{fig:cases}(g)]; the Spearman correlations follow the same pattern. The contact maps show the correspondence directly: contacts with strong mismatch coupling (dark blue, upper triangles) mirror the frustrated contacts (red, lower triangles) [Figs.~\ref{fig:cases}(d) and \ref{fig:cases}(h)]. The same spectral operation has markedly different effects in the two folds, revealing the role of structural organization.

\begin{figure}[tb]
\centering\includegraphics[width=0.60\textwidth]{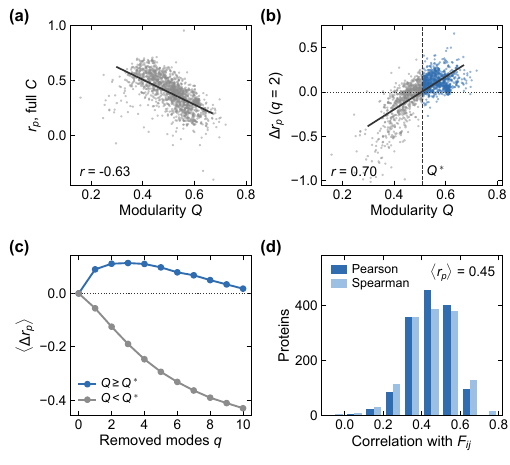}
\caption{Structural modularity determines when shared-mode removal reveals frustration-associated coupling across 1430 structures. (a) Correlation between $F_{ij}$ and the full covariance versus modularity $Q$. (b) Change in correlation upon removing two shared modes. (c) Mean change versus the number of removed modes $q$. (d) Distribution of Pearson (blue) and Spearman (light blue) correlations for the mismatch covariance. Grey: full covariance or $Q<Q^\ast$; blue: mismatch covariance or $Q\ge Q^\ast$.}
\label{fig:survey}
\end{figure}

\begin{figure}[tb]
\centering\includegraphics[width=0.60\textwidth]{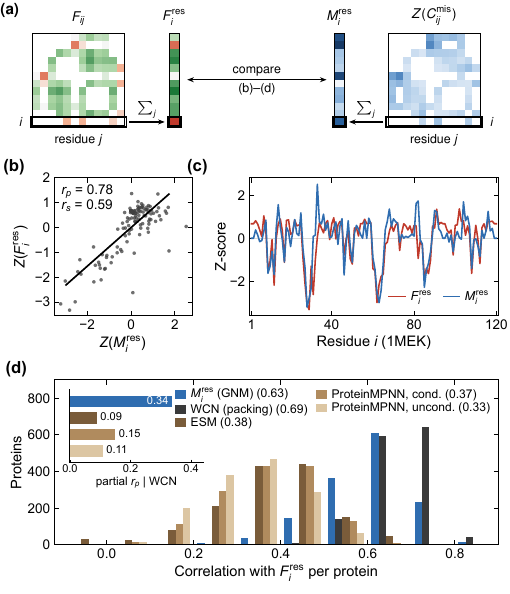}
\caption{Elastic mismatch retains a residue-level frustration signature beyond local packing. (a) Residue scores as row sums of the contact matrices, shown for 12 residues of 1MEK; the highlighted row is the residue with the largest $F_i^{\mathrm{res}}$. (b) Correlation of the Z-scored residue scores in 1MEK. (c) The same scores along the sequence. (d) Per-protein correlation with $F_i^{\mathrm{res}}$ for $M_i^{\mathrm{res}}$, the weighted contact number (WCN; sign reversed), ESM and ProteinMPNN over 1430 proteins; medians in parentheses. Inset: median partial correlation at fixed $\mathrm{WCN}_i$ and contact number, in the same colors.}
\label{fig:residue}
\end{figure}

\textit{Structural organization of the mechanical signature.---}
We examined this structural dependence across 1430 structures drawn from the enzyme, allosteric, monomeric and drug-target datasets of Chen et al.~\cite{Chen2020Frustratometer}. We retained structures with a complete atomistic frustration annotation and complete sequence-model scores, so that every survey analysis uses the same structures. With the full covariance, the association weakens with increasing modularity [$r=-0.63$, Fig.~\ref{fig:survey}(a)]: the more modular the fold, the more its covariance is dominated by the relative motion of its units. Removing two shared modes compensates for this trend: the change in $r_p$ increases systematically with $Q$, and its fitted trend crosses zero near $Q^\ast$ [$r=0.70$, Fig.~\ref{fig:survey}(b)]. In proteins with $Q\ge Q^\ast$, removal strengthens the association in 91\% of cases, with a mean increase of $0.11$, whereas in compact proteins it weakens the association, as anticipated by the absence of a separated shared subspace. The gain in modular proteins (blue) is near its maximum for $q=2$--$4$, motivating our choice of $q=2$, and decays slowly thereafter, whereas in compact proteins (grey) every removed mode reduces the association [Fig.~\ref{fig:survey}(c)]. Structural modularity thus determines how the frustration-associated mechanical response is distributed across the elastic spectrum.

With the modularity-adaptive choice of $q$, the mean contact-level correlation is $\langle r_p\rangle=0.45$, positive in all but 3 proteins, and the Pearson and Spearman distributions nearly coincide [Fig.~\ref{fig:survey}(d)]. The association has a broad maximum near $r_{\mathrm{eff}}\approx12$~\AA{} and $K\approx40$--$60$ (Figs.~\ref{fig:Sparam} and \ref{fig:SKdist}). It is much weaker for fully connected networks with distance-weighted springs (Fig.~\ref{fig:Sdist}) and remains stable across treatments of steric repulsion in the frustration calculation (Fig.~\ref{fig:Sannot}). The anisotropic network model (ANM)~\cite{Atilgan2001} shows similar cutoff and mode-removal trends (Fig.~\ref{fig:S6}).

Part of this association reflects burial, an important determinant of frustration~\cite{Ferreiro2007}: the contact number alone correlates with $F_{ij}$ almost as strongly ($r_p\approx-0.45$ on average). With burial controlled for, the association persists (mean partial $r_p=0.16$, positive in 90\% of proteins), and removing the two shared modes raises it from $0.07$ to $0.21$, in 87\% of proteins [Figs.~\ref{fig:Sburial}(c) and \ref{fig:Sburial}(d)]. Local packing and mechanical coupling through the fold thus both contribute, and the shared modes mask the latter.

\textit{Mechanical and energetic signatures at the residue level.---}
For each residue, we sum the frustration indices and the Z-scored mismatch couplings over its native contacts $\mathcal N_i$,
\begin{equation}
F_i^{\mathrm{res}}=\sum_{j\in\mathcal N_i}F_{ij},\qquad M_i^{\mathrm{res}}=\sum_{j\in\mathcal N_i}Z\!\left(C_{\mathrm{mis},ij}\right),
\label{eq:residue_scores}
\end{equation}
where $Z(\cdot)$ denotes the Z-score over the native contacts of the protein. Figure~\ref{fig:residue}(a) illustrates the construction for 12 residues of 1MEK: summing each row of the frustration matrix (left) and of the Z-scored mismatch matrix (right) yields the two residue profiles. A residue with frustrated contacts accumulates positive $F_{ij}$ in its row, together with strong mismatch couplings in the corresponding row of the mechanical matrix. In 1MEK the two residue scores are strongly correlated [$r_p=0.78$, Fig.~\ref{fig:residue}(b)], and their profiles follow similar patterns along the sequence [Fig.~\ref{fig:residue}(c)], including deep minima in buried, minimally frustrated segments. Across the survey, the residue-level correlation has a median of $0.63$.

A complementary description of local energetic preferences is provided by protein language models such as ESM~\cite{Rives2021,Lin2023} and by inverse-folding models such as ProteinMPNN~\cite{Dauparas2022}. Their amino-acid probabilities define statistical pseudo-energies, from which frustration-like scores follow by comparing the native residue with its alternatives, a statistical analogue of the atomistic decoy comparison. For ESM, the logits $z_i(a)$ at the masked position $i$ give $P_i(a)=e^{z_i(a)}/\sum_b e^{z_i(b)}$ and the pseudo-energy $E_i(a)=-\ln P_i(a)$; comparing the native residue $s_i$ with its 19 alternatives yields
\begin{equation}
F_i^{\mathrm{ESM}}=E_i(s_i)-\frac{1}{19}\sum_{a\neq s_i}E_i(a)=\frac{1}{19}\sum_{a\neq s_i}z_i(a)-z_i(s_i),
\label{eq:esm}
\end{equation}
which is large when the model disfavors the native amino acid. ProteinMPNN scores are constructed analogously from amino-acid probabilities given the native backbone, either with the rest of the native sequence (conditional) or without it (unconditional; \hyperref[sec:supplement]{Supplemental Material}). The two models carry different statistical constraints: ESM learns from sequence context alone, whereas ProteinMPNN uses the geometric environment of each site explicitly.

Across the survey, the frustration-like scores correlate with $F_i^{\mathrm{res}}$ with medians of $0.38$ (ESM), $0.37$ (ProteinMPNN conditional) and $0.33$ (unconditional), below the mechanical score [Fig.~\ref{fig:residue}(d)]: an elastic response computed without residue identities and statistical preferences learned from sequences and structures both track the frustration defined by atomistic energies.

Local packing shapes all these residue-level scores. The weighted contact number $\mathrm{WCN}_i=\sum_{k\neq i}r_{ik}^{-2}$~\cite{Lin2008WCN}, a geometric measure of local packing, is strongly anticorrelated with $F_i^{\mathrm{res}}$ (median $r_p=-0.69$), reflecting the tendency of buried residues to be minimally frustrated. The observed correlations may therefore partly arise from a shared dependence on burial. Moreover, $F_i^{\mathrm{res}}$ and $M_i^{\mathrm{res}}$ both sum over the same contacts, introducing a common dependence on contact number. Shuffling $F_{ij}$ among contacts within each protein reproduces much of the raw correlation for ESM and conditional ProteinMPNN. The mechanical association generally exceeds this baseline (Figs.~\ref{fig:S7} and \ref{fig:S8}). To isolate the mechanical information beyond these geometric effects, we compute within each protein the partial correlation between $M_i^{\mathrm{res}}$ and $F_i^{\mathrm{res}}$, controlling for both $\mathrm{WCN}_i$ and the contact number $|\mathcal N_i|$. With both controls, $M_i^{\mathrm{res}}$ retains a substantial positive association with $F_i^{\mathrm{res}}$ in nearly all proteins, whereas the pseudo-energies retain little [inset, Fig.~\ref{fig:residue}(d)]; their agreement with frustration, and with elastic mismatch, is largely explained by their shared dependence on burial (\hyperref[sec:supplement]{Supplemental Material}). Among residues with the same packing and contact number, those with stronger internal mechanical coupling tend to be more frustrated: elastic mismatch captures information about local energetic competition beyond what packing geometry encodes. 

\textit{Discussion.---} Our results establish that a network of identical springs, built without residue identities, retains a signature of local energetic frustration. The uniform spring model discards the specific energetics of the native fold but preserves the geometry they produced; local energetic competition is thus imprinted in the internal mechanical coupling of the fold, consistent with findings that predicted structural deformations encode perturbations of the energy landscape \cite{McBride2023,McBride2024}. This connection complements the use of atomic packing frustration to diagnose and refine protein structural models \cite{Chen2020Refinement}.

The extended-contact network makes the connection explicit. Built from the union of contacts accessible to nearby configurations, it has soft directions that remain soft in every one of them [Eq.~(\ref{eq:energy_bound})]. Removing these shared modes exposes the internal mechanical mismatch arising from the different restoring forces imposed by alternative contact sets [Fig.~\ref{fig:schematic}(b), right]. Atomistic frustration compares the energies of alternative local arrangements, whereas elastic mismatch captures the differences in the mechanical constraints they impose; their correspondence reflects the same competition seen from energetic and mechanical perspectives.

In modular folds, compliant motions of structural units and internal deformations occupy distinct parts of the low-frequency spectrum. The shared modes dominate covariance through their large amplitudes, although equipartition assigns every mode the same mean elastic energy \cite{Mitchell2016,Ravasio2019}. Removing them reveals the internal couplings in which configuration-dependent mismatch resides. Elastic-network analyses have associated slow modes with functional motions and fast modes with core stability \cite{Haliloglu1997,Bahar1998}. Crystallographic B-factors reinforce this distinction: their association with frustration is accounted for by burial alone (\hyperref[sec:supplement]{Supplemental Material}). Disordered solids show a related separation between quasi-localized modes associated with structural rearrangements and extended, phonon-like modes \cite{WidmerCooper2008,ManningLiu2011}.

Atomistic frustration, AI-derived pseudo-energies, and elastic mismatch provide complementary energetic, statistical, and mechanical views of the native fold. Their convergence across distinct physical and statistical representations supports a common structural organization of frustration. Much of this agreement reflects packing, yet elastic mismatch retains a substantial association with atomistic frustration even after controlling for packing. From the native contact network and its normal modes, elastic mismatch provides an efficient way to survey energetic competition across structures. Recent simulations show that matched mutations can reorganize contact networks differently depending on the parent structure \cite{XuEtAl2026Metalloenzyme}; comparing elastic mismatch across conformational states and structurally characterized mutants could reveal how changes in local frustration accompany the reorganization of internal mechanical couplings \cite{Ferreiro2011,Chen2022Azurin,Guan2024FrustrationAF2}. Packing-adjusted scores diverge at some catalytic residues (Fig.~\ref{fig:S9}), motivating a comparison across annotated catalytic and allosteric sites. Combined with protein language models and inverse-folding models, this approach could help predict how mutations and designed sequences redistribute energetic competition and mechanical response, providing a physical perspective on protein design.

\begin{acknowledgments}
We thank Kunihiko Kaneko, Mingchen Chen, Zhiqiang Yan, Hengyan Huang, and Xingyue Guan for helpful discussions.
This research was supported by the National Natural Science Foundation of China (12305052, 12574224, 12347102, 12322206, 12272340), Research Grants Council of Hong Kong (22302723), Guangdong Basic and Applied Basic Research Fund (2026A1515011563), Hong Kong Baptist University’s funding support (RC-FNRA-IG/22-23/SCI/03, RC-EMF/23-24/SCI/01), the grant from Wenzhou Institute, University of Chinese Academy of Sciences (WIUCASQD2023015), and the Wenzhou Applied Basic Research (Basic Research) Project (L20260007).
\end{acknowledgments}

\clearpage
\section*{Supplemental Material}
\label{sec:supplement}

\setcounter{section}{0}
\setcounter{subsection}{0}
\setcounter{figure}{0}
\setcounter{equation}{0}
\renewcommand{\thesection}{S\arabic{section}}
\renewcommand{\thesubsection}{\Alph{subsection}}
\renewcommand{\thefigure}{S\arabic{figure}}
\renewcommand{\theequation}{S\arabic{equation}}
\renewcommand{\theHsection}{supp.\arabic{section}}
\renewcommand{\theHsubsection}{\theHsection.\arabic{subsection}}
\renewcommand{\theHfigure}{supp.\arabic{figure}}
\renewcommand{\theHequation}{supp.\arabic{equation}}

This Supplemental Material provides the model definitions, mathematical derivations and robustness analyses underlying the main text. We first define the Gaussian-network covariance and establish the energy bound supplied by the extended-contact network. We then derive the shared low-frequency subspace, show how modular architecture separates collective and internal motions, and define elastic mismatch as a constrained mechanical response. The final sections specify the atomistic and sequence-derived scores and assess the construction across alternative frustration schemes, network choices, packing controls, model-derived scores and crystallographic ensembles.

\section{Gaussian network model and equilibrium covariance}

In the Gaussian network model (GNM), each residue is represented by its C$_\alpha$ atom, and a pair $(i,j)$ is connected by a harmonic spring of strength $\gamma$ when $r_{ij}<r_c$. Defining the incidence vector $b_{ij}=e_i-e_j$, where $e_i$ is the $i$th standard basis vector, the Kirchhoff matrix and elastic energy of a displacement field $x$ are
\begin{equation}
\Gamma(r_c)=\sum_{(ij):\,r_{ij}<r_c}b_{ij}b_{ij}^\top,\qquad
\mathcal H(x)=\frac{\gamma}{2}\sum_{(ij):\,r_{ij}<r_c}(x_i-x_j)^2=\frac{\gamma}{2}x^\top\Gamma(r_c)\,x .
\end{equation}
For a connected network, let $\Gamma u_\alpha=\lambda_\alpha u_\alpha$, with $0=\lambda_1<\lambda_2\leq\cdots\leq\lambda_N$. Excluding the translational zero mode, the equilibrium covariance is
\begin{equation}
C=\langle xx^\top\rangle=\frac{k_BT}{\gamma}\Gamma^+=\frac{k_BT}{\gamma}\sum_{\alpha=2}^{N}\frac{1}{\lambda_\alpha}u_\alpha u_\alpha^\top ,
\label{eq:gnm_cov}
\end{equation}
The factors $1/\lambda_\alpha$ make the lowest-frequency modes dominate residue correlations.

\section{Extended-contact network as a common-constraint reference}

\subsection{Contact inclusion and the elastic-energy bound}

Consider $M$ nearby native-like configurations with contact sets $E_m(r_c)$ and Kirchhoff matrices $\Gamma^{(m)}(r_c)$. They share the same $N$ labeled residue nodes, so all displacement fields and matrices act on a common space. In the scalar GNM, $x_i$ denotes one component of residue displacement. Assuming each network is connected, we remove the common translation $u_1=N^{-1/2}\mathbf 1$ and work in $\mathcal H_\perp=\{x:\mathbf 1^\top x=0\}$.

If every residue-pair distance differs from that of the reference structure by at most $\delta$, $|r^{(m)}_{ij}-r^{(0)}_{ij}|\leq\delta$, a contact of configuration $m$ satisfies $r^{(0)}_{ij}\leq r^{(m)}_{ij}+\delta<r_c+\delta$. Hence, for $r_{\mathrm{eff}}\geq r_c+\delta$,
\begin{equation}
E_m(r_c)\subseteq E_0(r_{\mathrm{eff}}).
\label{eq:contact_inclusion}
\end{equation}
Here $E_0(r_{\mathrm{eff}})$ is the contact set of the reference structure at the enlarged cutoff. For contact inclusion, the distance bound is needed only for pairs that form contacts in the covered configurations. If instead every residue moves by at most $\epsilon$, the triangle inequality gives the sufficient choice $r_{\mathrm{eff}}\geq r_c+2\epsilon$.

The extended-contact network $\Gamma_0=\Gamma^{(0)}(r_{\mathrm{eff}})$ contains every contact in the covered configurations. Its difference from an individual network is
\begin{equation}
\Gamma_0-\Gamma^{(m)}(r_c)=\sum_{e\in E_0\setminus E_m}b_eb_e^\top.
\label{eq:constraint_difference}
\end{equation}
Each added-contact term is positive semidefinite because $x^\top b_eb_e^\top x=(x_i-x_j)^2\geq0$. Therefore,
\begin{equation}
\Gamma^{(m)}(r_c)\preceq\Gamma_0.
\label{eq:matrix_bound}
\end{equation}
Equivalently, the harmonic energies of the same displacement pattern in the two networks satisfy
\begin{equation}
\mathcal H_0(x)-\mathcal H_m(x)=\frac{\gamma}{2}\sum_{e\in E_0\setminus E_m}(b_e^\top x)^2\geq0.
\label{eq:energy_difference}
\end{equation}
Thus, any displacement that is soft in the extended network is also soft in every covered configuration, giving the common-softness bound used in the main text. The result requires contact inclusion and identical spring strengths; the extended reference may also contain contacts absent from the particular ensemble.

The bound also guides the choice of $r_{\mathrm{eff}}$: a moderate enlargement captures nearby contact variations, whereas an excessive one introduces constraints that accessible configurations need not share. The strongest association occurs at $r_{\mathrm{eff}}\approx12$~\AA{} [Fig.~\ref{fig:Sparam}(a)], corresponding to $\delta\approx4$--$5$~\AA{} beyond the conventional GNM cutoff of $7$--$8$~\AA.

\subsection{Comparison with the ensemble-averaged network}

The ensemble-averaged network, $\overline\Gamma=M^{-1}\sum_m\Gamma^{(m)}=\sum_{i<j}p_{ij}b_{ij}b_{ij}^\top$, is a natural alternative: each contact is weighted by its occurrence probability $p_{ij}$, and its low-frequency modes describe the mean connectivity. Equation~(\ref{eq:matrix_bound}) gives $\overline\Gamma\preceq\Gamma_0$, but the constructions serve different purposes. The average network assigns fractional weights, whereas $\Gamma_0$ assigns full strength to every included contact. The latter is therefore a common-constraint reference whose soft modes remain soft in every covered configuration and which can be constructed from one native structure. Only this low-frequency subspace is used below.

\section{Shared low-frequency subspace}\label{sec:shared_subspace}

\subsection{Common soft motions across configurations}

Let $\Gamma_0u_\alpha=\lambda_\alpha u_\alpha$, with $0=\lambda_1<\lambda_2\leq\cdots\leq\lambda_N$ and orthonormal eigenvectors. For $1\leq q\leq N-2$, define
\begin{equation}
U_{\mathrm{sh}}=(u_2,\ldots,u_{q+1}),\qquad P_{\mathrm{sh}}=U_{\mathrm{sh}}U_{\mathrm{sh}}^\top.
\label{eq:shared_basis}
\end{equation}
The Rayleigh--Ritz principle identifies this as the $q$-dimensional subspace that minimizes the largest Rayleigh quotient in $\mathcal H_\perp$. For a normalized vector $u=\sum_{\alpha=2}^{q+1}a_\alpha u_\alpha$ in this subspace, $\sum_\alpha|a_\alpha|^2=1$, and
\begin{equation}
u^\top\Gamma^{(m)}u\leq u^\top\Gamma_0u=\sum_{\alpha=2}^{q+1}\lambda_\alpha|a_\alpha|^2\leq\lambda_{q+1}.
\label{eq:shared_energy_bound}
\end{equation}
This bound applies to every linear combination of the selected modes in every covered configuration. The selected modes therefore span a common space of compliant displacements, even when individual eigenvectors change between configurations.

\subsection{Overlap with configuration-specific low-frequency modes}

For configuration $m$, let $\Gamma^{(m)}v^{(m)}_\beta=\lambda^{(m)}_\beta v^{(m)}_\beta$, with $v^{(m)}_1=u_1$, and define $V_m=(v^{(m)}_2,\ldots,v^{(m)}_{q+1})$ and $P_m=V_mV_m^\top$. Any $u\in\mathcal H_\perp$ splits into its projection onto the lowest $q$ modes and the orthogonal component,
\begin{equation}
u=P_mu+(I-P_m)u,\qquad (I-P_m)u=\sum_{\beta=q+2}^{N}\bigl(v^{(m)\top}_\beta u\bigr)v^{(m)}_\beta.
\label{eq:mode_decomposition}
\end{equation}
By eigenvector orthogonality, the energy has no cross terms between these components. Every mode outside the lowest $q$ has eigenvalue at least $\lambda^{(m)}_{q+2}$, so
\begin{equation}
u^\top\Gamma^{(m)}u=\sum_{\beta=2}^{N}\lambda^{(m)}_\beta\bigl|v^{(m)\top}_\beta u\bigr|^2\geq\lambda^{(m)}_{q+2}\,\|(I-P_m)u\|^2.
\label{eq:leakage_energy_bound}
\end{equation}
Combining this lower bound with Eq.~(\ref{eq:shared_energy_bound}) yields, for every unit vector in the shared subspace,
\begin{equation}
\|(I-P_m)u\|^2\leq\frac{\lambda_{q+1}}{\lambda^{(m)}_{q+2}},\qquad \|(I-P_m)U_{\mathrm{sh}}\|_2^2\leq\frac{\lambda_{q+1}}{\lambda^{(m)}_{q+2}}.
\label{eq:operator_subspace_bound}
\end{equation}
Here $\|\cdot\|_2$ is the spectral norm. The bound shows that a soft displacement has little weight in stiff internal modes: such a component would otherwise exceed its energy bound. The separation is controlled by the selected eigenvalues of the extended network relative to the first excluded eigenvalue of the individual configuration.

A complementary bound controls the total subspace overlap. Applying Eq.~(\ref{eq:leakage_energy_bound}) to each $u_\alpha$, together with $u_\alpha^\top\Gamma^{(m)}u_\alpha\leq\lambda_\alpha$, gives
\begin{equation}
\|(I-P_m)U_{\mathrm{sh}}\|_F^2=\sum_{\alpha=2}^{q+1}\|(I-P_m)u_\alpha\|^2\leq\frac{\sum_{\alpha=2}^{q+1}\lambda_\alpha}{\lambda^{(m)}_{q+2}}.
\label{eq:full_subspace_bound}
\end{equation}
If $\theta^{(m)}_1,\ldots,\theta^{(m)}_q$ are the principal angles between the two subspaces, the squared singular values of $V_m^\top U_{\mathrm{sh}}$ are $\cos^2\theta^{(m)}_a$. The mean fraction outside the low-frequency subspace is therefore
\begin{equation}
\ell_m(q)=\frac{1}{q}\|(I-P_m)U_{\mathrm{sh}}\|_F^2=1-\frac{1}{q}\|V_m^\top U_{\mathrm{sh}}\|_F^2=\frac{1}{q}\sum_{a=1}^{q}\sin^2\theta^{(m)}_a.
\label{eq:mean_subspace_leakage}
\end{equation}
The leakage is zero for identical subspaces and one for orthogonal subspaces. Because it depends on the principal angles, it is invariant to rotations or permutations within either basis: individual modes may rotate or exchange order while the shared subspace remains intact.

For an ensemble, the sufficient condition can be expressed uniformly as
\begin{equation}
\eta_q=\frac{\lambda_{q+1}}{\min_m\lambda^{(m)}_{q+2}}\ll1,\qquad \ell_m(q)\leq\eta_q,\qquad \sin^2\theta^{(m)}_{\max}\leq\eta_q.
\label{eq:uniform_subspace_condition}
\end{equation}
The condition has a direct interpretation: the extended network supplies a low-energy band, while the stiffness above that band in each configuration confines the same motions to its own low-frequency subspace. Together, these properties establish the shared-subspace interpretation used in the main text.

\subsection{Modular architecture and spectral separation}

A network of internally connected modules with weak links between them provides a sufficient construction for this spectral separation~\cite{Chung1997,Newman2006,vonLuxburg2007}. Consider a fixed partition into $c\geq2$ modules, each containing at least two nodes, that is preserved across the covered configurations. Decompose each Kirchhoff matrix into intramodule and intermodule contacts,
\begin{equation}
\Gamma^{(m)}=A_m+B_m,\qquad A_m=\operatorname{diag}(A_{m,1},\ldots,A_{m,c}),\qquad \Gamma_0=A_0+B_0.
\label{eq:module_decomposition}
\end{equation}
All terms are positive semidefinite. Let $\mathcal T$ denote the $c$-dimensional space of displacement fields that are constant within each module, and let $P_{\mathcal T}$ be its orthogonal projector. Such a field produces no intramodule deformation, so $A_mt=0$ for every $t\in\mathcal T$. After removing global translation, $c-1$ independent relative motions remain in the scalar GNM.

Let $g_{m,a}$ be the smallest nonzero eigenvalue of the intramodule Laplacian $A_{m,a}$, and suppose the internal stiffness remains bounded below throughout the ensemble by $g=\min_{m,a}g_{m,a}>0$. The block spectra then give
\begin{equation}
A_m\succeq g(I-P_{\mathcal T}),\qquad x^\top\Gamma^{(m)}x\geq g\|(I-P_{\mathcal T})x\|^2.
\label{eq:internal_stiffness_bound}
\end{equation}
Thus, internal deformation costs at least a scale set by $g$. The competing scale is the largest energy assigned by the extended network to a normalized coherent relative motion,
\begin{equation}
\beta_0=\max_{\substack{t\in\mathcal T\cap\mathcal H_\perp\\ \|t\|=1}}t^\top B_0t.
\label{eq:intermodule_scale}
\end{equation}
Only intermodule contacts contribute to $\beta_0$. The weak-coupling regime is therefore $\beta_0/g\ll1$, where collective intermodule motion is much softer than deformation within a module.

Using $\mathcal T$ as a trial space in the min--max principle gives an upper bound $\beta_0$ on the $c$th eigenvalue of $\Gamma_0$. Each $A_m$ has exactly $c$ zero modes, and its next eigenvalue is at least $g$; adding the positive-semidefinite $B_m$ cannot lower it. Thus,
\begin{equation}
\lambda_c(\Gamma_0)\leq\beta_0,\qquad \lambda_{c+1}(\Gamma^{(m)})\geq\lambda_{c+1}(A_m)\geq g.
\label{eq:module_spectral_bounds}
\end{equation}
For $q=c-1$, Eq.~(\ref{eq:uniform_subspace_condition}) now follows directly:
\begin{equation}
\eta_{c-1}\leq\frac{\beta_0}{g},\qquad \ell_m(c-1)\leq\frac{\beta_0}{g}.
\label{eq:module_overlap_bound}
\end{equation}
Any normalized vector in the selected subspace also satisfies $u^\top\Gamma^{(m)}u\leq\beta_0$, so Eq.~(\ref{eq:internal_stiffness_bound}) gives $\|(I-P_{\mathcal T})u\|^2\leq\beta_0/g$. The shared motions are consequently nearly uniform within each module and deform mainly the intermodule links. Local contacts may rearrange while these motions persist, as long as intramodule stiffness remains high and intermodule coupling remains weak. This gives a concrete structural basis for the spectral separation used in the main text.

\subsection{Operational selection in the protein survey}

The modular construction gives an idealized origin for the separated band. In the protein survey, we compute the modularity $Q$ of $\Gamma_0$ with the Louvain algorithm~\cite{Newman2006,Blondel2008}. Shared modes are removed ($q=2$) when $Q\geq Q^\ast=0.51$, and the full resolved covariance is used ($q=0$) otherwise. $Q$ is computed once for each protein, from its 12-\AA\ extended network, and used at every cutoff and for both elastic network models. The threshold is empirical, close to where the fitted change of $r_p$ upon removing two modes crosses zero [Fig.~\ref{fig:survey}(b) of the main text]; the mean correlation over the survey changes by less than $0.01$ for $Q^\ast$ between $0.45$ and $0.52$. This operational rule selects the dominant collective band; its dependence on $q$ is assessed in Fig.~\ref{fig:survey}(c) of the main text. For the idealized partition, $q=c-1$ counts the independent relative motions of the modules. The survey uses $q=2$ as a practical choice supported by its performance across modular structures.

The two-domain NAD-dependent D-glycerate dehydrogenase subunit (PDB: 1GDH)~\cite{Goldberg1994} ($Q=0.56$) has $\lambda_2/\lambda_3=0.22$, compared with $0.67$ for the compact N-terminal thioredoxin-like domain of human protein disulfide isomerase (PDB: 1MEK)~\cite{Kemmink1996} ($Q=0.42$). To characterize the full two-mode band used in the survey, we measure its weight in the resolved covariance,
\begin{equation}
w_{\mathrm{sh}}=\frac{\sum_{\alpha=2}^{3}\lambda_\alpha^{-1}}{\sum_{\alpha=2}^{K+1}\lambda_\alpha^{-1}}.
\label{eq:shared_spectral_weight}
\end{equation}
Across the survey, $Q$ tracks $w_{\mathrm{sh}}$ (Spearman $\rho=0.65$, or $0.68$ at fixed protein size), confirming that modularity identifies structures in which the two softest modes dominate the resolved response ($w_{\mathrm{sh}}=0.41$ for 1GDH; Fig.~\ref{fig:schematic}(c) of the main text). The spectral weight predicts the gain from mode removal about as well as $Q$ does ($\rho=0.66$ versus $0.68$; $0.56$ versus $0.44$ at fixed protein size) [Fig.~\ref{fig:Sburial}(a),(b)]. By contrast, the ratio $\lambda_3/\lambda_4$ is a weaker predictor ($\rho=-0.29$), showing that the gain depends more on the weight of the selected band than on the gap at its upper edge. Compact single-domain proteins generally have a more continuous low-frequency spectrum, so their full resolved covariance is retained. The crystallographic ensembles in Sec.~\ref{sec:crystal_ensembles} test contact coverage and subspace persistence across observed conformations.

\section{Elastic mismatch and constrained response}

\subsection{Equipartition of total contact deformation}

The mean-square deformation of the contacts of $\Gamma_0$ decomposes over its modes as
\begin{equation}
\sum_{e\in E_0}\langle(b_e^\top x)^2\rangle=\frac{k_BT}{\gamma}\operatorname{Tr}\!\left(\Gamma_0\Gamma_0^+\right)=\frac{k_BT}{\gamma}\sum_{\alpha=2}^{N}\frac{u_\alpha^\top\Gamma_0u_\alpha}{\lambda_\alpha}=\frac{k_BT}{\gamma}(N-1).
\end{equation}
Thus, every mode contributes exactly $k_BT/\gamma$ to the total deformation summed over contacts, independent of frequency. Its contribution to residue covariance, however, is weighted by $1/\lambda_\alpha$.

\subsection{Spectral resolution and covariance decomposition}

The bound in Eq.~(\ref{eq:matrix_bound}) is one-sided: it ensures that modes soft in $\Gamma_0$ remain soft in every covered configuration, but gives no corresponding guarantee for stiff modes. High-frequency modes can be localized and derive part of their stiffness from shell contacts, $r_c<r_{ij}\leq r_{\mathrm{eff}}$, that are absent from individual configurations. Because these modes are more sensitive to the extended-network construction, we retain only the first $K$ nonzero modes ($K=50$; Fig.~\ref{fig:Sparam}) and decompose their covariance (in units of $k_BT/\gamma$) into shared and mismatch components,
\begin{equation}
C_0^{(K)}=\sum_{\alpha=2}^{K+1}\frac{u_\alpha u_\alpha^\top}{\lambda_\alpha}=C_{\mathrm{sh}}+C_{\mathrm{mis}},\qquad
C_{\mathrm{sh}}=\sum_{\alpha=2}^{q+1}\frac{u_\alpha u_\alpha^\top}{\lambda_\alpha},\qquad
C_{\mathrm{mis}}=\sum_{\alpha=q+2}^{K+1}\frac{u_\alpha u_\alpha^\top}{\lambda_\alpha}.
\label{eq:split}
\end{equation}
Since the shared modes are eigenvectors of $\Gamma_0$, this split is equivalently $C_{\mathrm{mis}}=(I-P_{\mathrm{sh}})C_0^{(K)}(I-P_{\mathrm{sh}})$, with $P_{\mathrm{sh}}=U_{\mathrm{sh}}U_{\mathrm{sh}}^\top$. The decomposition is exact for fixed $q$ and $K$.

\subsection{Mechanical interpretation of the contact-level score}

Let a weak generalized force $f$ act on the protein, $\mathcal H_f(x)=\frac{\gamma}{2}x^\top\Gamma_0x-f^\top x$, and let the displacement be restricted to the resolved modes outside the shared subspace, $x=\sum_{\alpha=q+2}^{K+1}a_\alpha u_\alpha$, i.e., with the shared collective coordinates held fixed. Minimizing over each amplitude gives $a^\ast_\alpha=u_\alpha^\top f/(\gamma\lambda_\alpha)$, hence
\begin{equation}
x^\ast=\frac{1}{\gamma}C_{\mathrm{mis}}f,\qquad
\Delta E_{\mathrm{mis}}=-\mathcal H_f(x^\ast)=\frac{1}{2\gamma}f^\top C_{\mathrm{mis}}f .
\label{eq:constrained_response}
\end{equation}
Thus, $C_{\mathrm{mis}}/\gamma$ is the susceptibility of the resolved degrees of freedom with the shared coordinates held fixed, and $\Delta E_{\mathrm{mis}}$ is the energy released by their relaxation. A force confined to the shared subspace produces no such response. The force $f$ can represent an applied weak perturbation or the linearized mechanical effect of a local interaction during a conformational change.

For forces on two residues, $f=f_ie_i+f_je_j$, the cross term of $\Delta E_{\mathrm{mis}}$ gives
\begin{equation}
\frac{\partial^2\Delta E_{\mathrm{mis}}}{\partial f_i\,\partial f_j}=\frac{1}{\gamma}C_{\mathrm{mis},ij},
\end{equation}
This motivates the contact-level score $M^{\mathrm{con}}_{ij}=C_{\mathrm{mis},ij}$. For nearly all native contacts, $C_{\mathrm{mis},ij}$ is positive and therefore measures the strength of the residual coupling. It is distinct from the relative compliance of the contact, $(e_i-e_j)^\top C_{\mathrm{mis}}(e_i-e_j)=C_{\mathrm{mis},ii}+C_{\mathrm{mis},jj}-2C_{\mathrm{mis},ij}$, which measures how readily the inter-residue separation changes. Two residues can move strongly together while their separation changes little. Thus, $M^{\mathrm{con}}_{ij}$ measures cooperative mechanical response rather than local contact softness. The residue-level scores $M_i^{\mathrm{res}}$ and $F_i^{\mathrm{res}}$ are defined in Eq.~(4) of the main text; both mechanical scores depend only on structural coordinates.

\section{Atomistic frustration and sequence-derived scores}

\subsection{Atomistic local-frustration index}

We use the structures and atomistic local-frustration annotations compiled by Chen et al.~\cite{Chen2020Frustratometer}, which were evaluated with the all-atom Rosetta energy function. For each contact $(i,j)$, decoys are generated by randomly shuffling the sequence and repacking side chains on the fixed native backbone. The frustration index is the Z-score of the native contact energy relative to this decoy distribution,
\begin{equation}
F_{ij}=\frac{E^{N}_{ij}-\langle E^{D}_{ij}\rangle}{\sigma^{D}_{ij}} .
\end{equation}
Positive $F_{ij}$ indicates that the native interaction is less favorable than its alternatives and is therefore more frustrated; the coarse-grained Frustratometer uses the opposite sign convention~\cite{Ferreiro2007}. Because side-chain repacking keeps the backbone fixed, the steep $r^{-12}$ repulsive Lennard-Jones term ($\mathrm{LJ}_{\mathrm{rep}}$) can introduce clashes that minor backbone relaxation would remove. We therefore use the default \scheme{Function1} annotation, which omits $\mathrm{LJ}_{\mathrm{rep}}$ but retains the attractive term ($\mathrm{LJ}_{\mathrm{attr}}$). We analyze the contacts listed in each structure's output. These annotations enter only the correlation analysis; $C_{\mathrm{mis}}$ is calculated independently from the native structure.

\subsection{Sequence-derived residue scores}\label{sec:seqscores}

We derive residue-level statistical energies from the masked protein language model ESM~\cite{Rives2021,Lin2023}. For a wild-type sequence $\mathbf s=(s_1,\ldots,s_L)$, we replace each residue $s_i$ in turn with a \texttt{<mask>} token and retain the remaining sequence context $\mathbf s_{\setminus i}$. The logits $z_i(a)$ for the 20 standard amino acids $a\in\mathcal A$ define the pseudo-energy
\begin{equation}
E_i(a)=-\ln P(a\mid\mathbf s_{\setminus i})=-\ln\frac{\exp[z_i(a)]}{\sum_{a'\in\mathcal A}\exp[z_i(a')]} .
\label{eq:esm_energy}
\end{equation}
The native residue is compared with the local decoy ensemble of its 19 alternatives, $\mathcal D_i=\mathcal A\setminus\{s_i\}$,
\begin{equation}
F_i^{\mathrm{ESM}}=E_i(s_i)-\frac{1}{19}\sum_{a\in\mathcal D_i}E_i(a),
\label{eq:esm_frustration}
\end{equation}
Thus, $F_i^{\mathrm{ESM}}<0$ identifies sites favored by the sequence context, whereas $F_i^{\mathrm{ESM}}>0$ indicates that the model favors alternative residues. The log-normalization is common to all amino acids at a site and cancels, leaving a difference of logits,
\begin{equation}
F_i^{\mathrm{ESM}}=\frac{1}{19}\sum_{a\in\mathcal D_i}z_i(a)-z_i(s_i).
\end{equation}

The inverse-folding model ProteinMPNN assigns amino-acid probabilities conditioned on the backbone structure~\cite{Dauparas2022}. We use its conditional and unconditional modes. The conditional probability $P_i^{\mathrm{c}}(a)=P(a\mid\mathcal B,\mathbf s_{\setminus i})$ uses the native backbone and the remaining native sequence, whereas $P_i^{\mathrm{u}}(a)=P(a\mid\mathcal B)$ uses the backbone alone. The corresponding pseudo-energies, $E_i^{\mathrm{c,u}}(a)=-\ln P_i^{\mathrm{c,u}}(a)$, give frustration-like scores $F_i^{\mathrm{MPNN}}$ through the same native-versus-19-alternatives comparison as in Eq.~(\ref{eq:esm_frustration}).

\section{Robustness and supplementary analyses}

The following analyses test the dependence of the mechanical signature on the frustration-energy scheme, network construction and spectral resolution. We then separate packing from mechanical coupling, compare the mechanical and AI-derived residue scores directly, and test the extended-contact construction against crystallographic ensembles and B-factors. We also compare the GNM with the ANM, establish a permutation baseline for residue-level correlations and examine residues where the two scores diverge.

\subsection{Robustness to alternative frustration annotations}

\begin{figure}[!htbp]
\includegraphics[width=\textwidth]{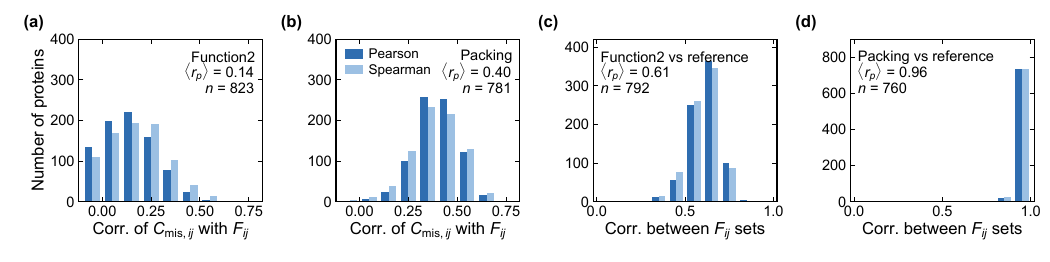}
\caption{The mechanical association depends on the energetic terms retained in the frustration annotation. (a),(b) Correlation between $C_{\mathrm{mis},ij}$ and $F_{ij}$ for the \scheme{Function2} and \scheme{Packing} schemes. (c),(d) Correlation of each scheme with the reference \scheme{Function1} annotation.}
\label{fig:Sannot}
\end{figure}

We repeated the contact-level analysis with two alternative energy schemes for atomistic frustration~\cite{Chen2020Frustratometer}, using the 781 enzyme structures for which all three annotations are available (Fig.~\ref{fig:Sannot}). This is the only analysis not restricted to the 1430-structure survey. The \scheme{Packing} scheme retains both $\mathrm{LJ}_{\mathrm{rep}}$ and $\mathrm{LJ}_{\mathrm{attr}}$ and is therefore sensitive to steric clashes and packing on the fixed backbone. The \scheme{Function2} scheme omits both terms and retains chemically specific interactions, including electrostatics, hydrogen bonding and solvation. The \scheme{Packing} annotation agrees almost perfectly with the reference annotation ($\langle r_p\rangle=0.96$) and reproduces the association with the mismatch covariance ($\langle r_p\rangle=0.40$); the signature is thus insensitive to how steric repulsion is treated. The \scheme{Function2} annotation agrees only moderately with the reference ($\langle r_p\rangle=0.61$), and its association with the mismatch covariance is correspondingly weaker ($\langle r_p\rangle=0.14$). The stronger correspondence with the reference and \scheme{Packing} annotations highlights the contribution of van der Waals attraction to the measured mechanical association.

\subsection{Choice of contact cutoff and spectral resolution}

\begin{figure}[!htbp]
\includegraphics[width=\textwidth]{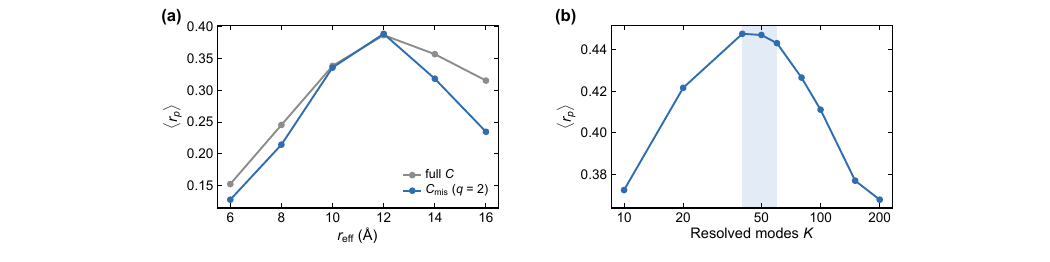}
\caption{An intermediate contact scale and a finite spectral band maximize the frustration association. (a) Mean correlation between $F_{ij}$ and the full (grey) or mismatch ($q=2$, blue) covariance versus $r_{\mathrm{eff}}$. (b) Mean correlation of the mismatch covariance with modularity-adaptive $q$ versus the number of resolved modes $K$; shaded region: $K=40$--$60$.}
\label{fig:Sparam}
\end{figure}

The mismatch band is controlled by the extended cutoff $r_{\mathrm{eff}}$ and the number $K$ of retained modes (Fig.~\ref{fig:Sparam}). For both the full and mismatch covariances, the mean correlation is largest near $r_{\mathrm{eff}}\approx12$~\AA{} and decreases at smaller or larger cutoffs [Fig.~\ref{fig:Sparam}(a)]. This intermediate scale captures nearby contact alternatives without adding excessive constraints. With the modularity-adaptive choice of $q$, the association has a broad maximum at $K\approx40$--$60$ and decreases when higher-frequency modes are included [Fig.~\ref{fig:Sparam}(b)], consistent with the one-sided energy bound in Eq.~(\ref{eq:matrix_bound}).

\subsection{Dependence on contact-network topology}

\begin{figure}[!htbp]
\includegraphics[width=\textwidth]{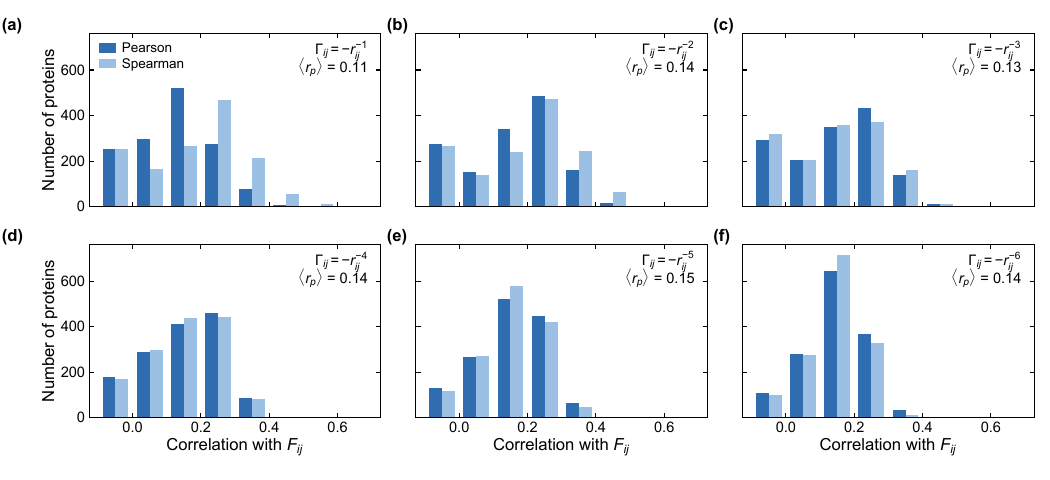}
\caption{Fully connected distance-weighted networks do not reproduce the contact-topology association. Distributions of the correlation between the mismatch covariance and $F_{ij}$ for $\Gamma_{ij}=-r_{ij}^{-p}$, $p=1$--$6$ (a)--(f).}
\label{fig:Sdist}
\end{figure}

To test whether the result follows from contact topology or from distance-dependent spring strengths alone, we analyzed fully connected networks with $\Gamma_{ij}=-r_{ij}^{-p}$ for $p=1,\ldots,6$, removing the two lowest modes in every protein (Fig.~\ref{fig:Sdist}). All six networks give much weaker associations ($\langle r_p\rangle=0.11$--$0.15$) than the extended-contact network. The signal therefore depends on the finite-range contact topology of $\Gamma_0$, rather than on a smooth distance-weighted interaction.

\subsection{Sensitivity to the number of resolved modes}

\begin{figure}[!htbp]
\includegraphics[width=\textwidth]{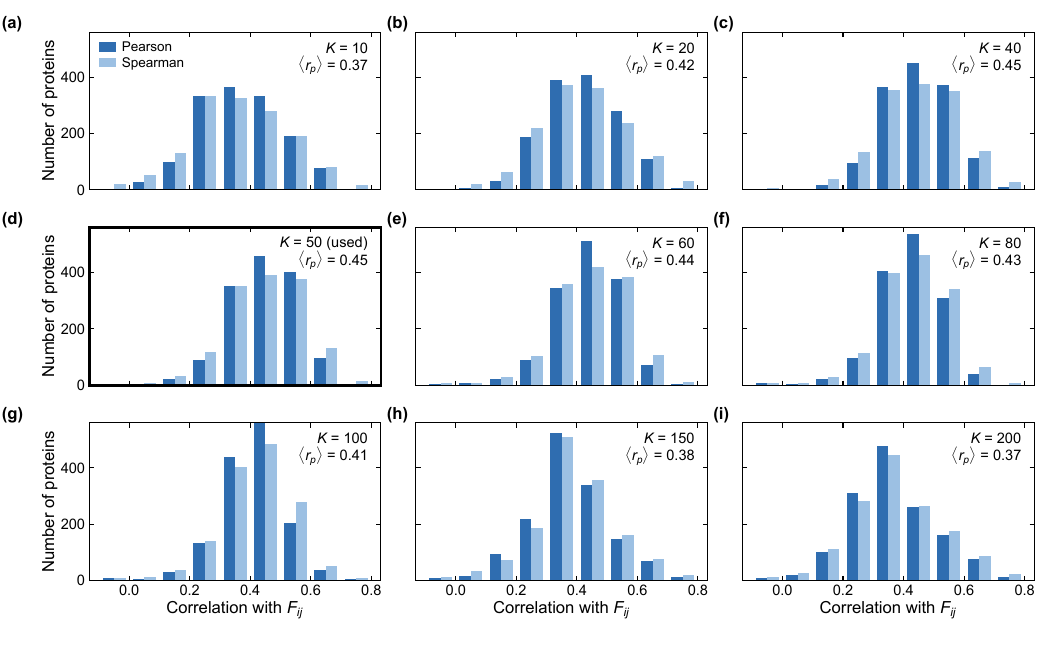}
\caption{The frustration association is concentrated in an intermediate band of normal modes. Distributions of the correlation between the mismatch covariance and $F_{ij}$ for $K=10$--$200$ (a)--(i); $K=50$ is used throughout.}
\label{fig:SKdist}
\end{figure}

Figure~\ref{fig:SKdist} resolves the distributions underlying Fig.~\ref{fig:Sparam}(b). The correlations increase as $K$ approaches $40$--$60$, then decline as the retained band extends into the high-frequency spectrum.

\subsection{Separating packing from mechanical coupling}

\begin{figure}[!htbp]
\includegraphics[width=\textwidth]{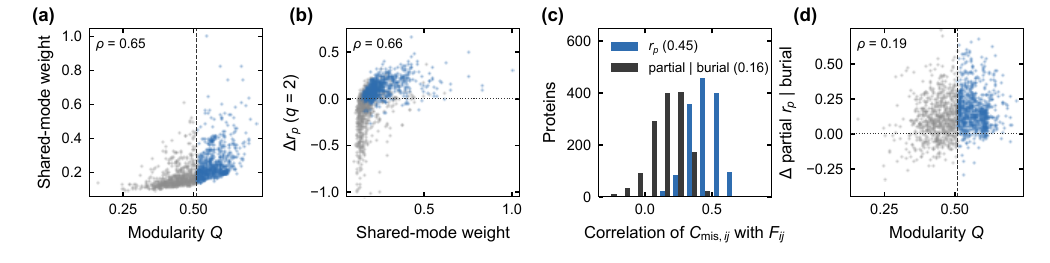}
\caption{Modularity tracks shared-mode weight, while removing these modes strengthens the packing-controlled frustration association. (a) Weight $w_{\mathrm{sh}}$ of the two lowest modes in the resolved covariance versus modularity $Q$. (b) Gain $\Delta r_p$ after removing two modes versus $w_{\mathrm{sh}}$. (c) Raw correlation of $C_{\mathrm{mis},ij}$ with $F_{ij}$ (blue) and partial correlation after controlling for burial (dark grey). (d) Change in the burial-controlled partial correlation after mode removal. Blue: $Q\geq Q^\ast$; grey: $Q<Q^\ast$.}
\label{fig:Sburial}
\end{figure}

Burial is a major source of correlation because buried residues tend to have more contacts, smaller fluctuations and less frustrated interactions. To separate this contribution from mechanical coupling, we calculated partial correlations between $C_{\mathrm{mis},ij}$ and $F_{ij}$ while controlling for two pairwise burial measures: the sum of contact numbers $n_i+n_j$ within $7.3$~\AA{} and the sum of weighted contact numbers $\mathrm{WCN}_i+\mathrm{WCN}_j$, where $\mathrm{WCN}_i=\sum_{k\neq i}r_{ik}^{-2}$~\cite{Lin2008WCN}. We also controlled for the fluctuation magnitude $C_{\mathrm{mis},ii}+C_{\mathrm{mis},jj}$. Burial alone correlates with $F_{ij}$ nearly as strongly as the mismatch covariance (mean $r_p=-0.45$ and $-0.48$ for the two measures). The mechanical association remains after controlling for burial (mean partial $r_p=0.16$, positive in 90\% of proteins) and after additionally controlling for fluctuation magnitude ($0.13$, positive in 88\%) [Fig.~\ref{fig:Sburial}(c)].

Removing shared modes further strengthens the burial-controlled association: the partial correlation rises from $0.06$ to $0.23$ in modular proteins (an increase in 94\% of cases) and from $0.08$ to $0.19$ in compact proteins (78\%) [Fig.~\ref{fig:Sburial}(d)]. In compact proteins, the raw correlation decreases [Fig.~\ref{fig:survey}(b) of the main text] because their lowest modes largely follow the burial profile, which is itself correlated with frustration.

At the residue level, WCN alone correlates with $F_i^{\mathrm{res}}$ more strongly than $M_i^{\mathrm{res}}$ does (median $|r_p|=0.69$ versus $0.63$). After controlling for WCN and contact number, however, $M_i^{\mathrm{res}}$ retains a partial correlation of $0.34$ (positive in 98\% of proteins). The corresponding values for the sequence-based scores are $0.15$ for ProteinMPNN conditional (96\%), $0.11$ for unconditional (91\%) and $0.09$ for ESM (71\%) [inset of Fig.~\ref{fig:residue}(d) of the main text].

\subsection{Direct comparison with AI-derived residue scores}

Figure~\ref{fig:residue}(d) of the main text compares each residue score with the Frustratometer score $F_i^{\mathrm{res}}$. Here we compare the mechanical score $M_i^{\mathrm{res}}$ directly with the ESM and ProteinMPNN pseudo-energies (Sec.~\ref{sec:seqscores}) across residues in the same proteins. The median correlation is $0.34$ with $F_i^{\mathrm{ESM}}$ (positive in 97\% of proteins), close to the correlation between ESM and $F_i^{\mathrm{res}}$ ($0.38$); the corresponding medians for ProteinMPNN are $0.17$ (conditional) and $0.15$ (unconditional). After controlling for $\mathrm{WCN}_i$ and contact number, the direct associations fall to $0.07$ for ESM (positive in 74\% of proteins) and $-0.03$ for ProteinMPNN (35\%). Thus, the mechanical and model-derived scores share a residue-level pattern largely organized by burial, whereas the packing-adjusted mechanical coupling captures information not supplied by the sequence and inverse-folding scores.

\subsection{Contact coverage and subspace persistence in crystal ensembles}\label{sec:crystal_ensembles}

The construction of $\Gamma_0$ assumes that nearby configurations remain within a distance tolerance $\delta$ and are therefore covered by the extended contact set [Eq.~(\ref{eq:contact_inclusion})]. We tested this assumption using crystal structures of three ligand-bound systems: cyclooxygenase-1 and cyclooxygenase-2 ($L=551$, 50 structures each) and the EGFR kinase domain ($L=254$, 62 structures). Taking each structure in turn as the reference, the maximal distance shift among contacting pairs has a median of $0.16$--$0.34$~\AA{} and a 95th percentile of $0.98$--$1.97$~\AA, well below $\delta\approx4$--$5$~\AA. At $r_{\mathrm{eff}}=12$~\AA, the extended network consequently contains $99.9$--$100\%$ of the contacts in the other structures, compared with a $2$--$3\%$ loss at the native cutoff.

The shared subspace of $\Gamma_0$ is also preserved across these ensembles. The fraction of its lowest mode lying outside the lowest mode of an individual structure is $0.026$--$0.051$, compared with $0.99$ for a random direction. For two-, three- and four-dimensional subspaces, the fraction outside ranges from $0.09$ to $0.37$. The lowest direction is therefore especially stable, while larger subspaces show more redistribution near the selected spectral boundary. As Eq.~(\ref{eq:mean_subspace_leakage}) shows, rotations within a retained subspace do not change this overlap. These tests directly assess the persistence of low-frequency motions across observed conformations. Consistent with the common-constraint construction, $C_{\mathrm{mis}}$ built on $\Gamma_0$ tracks frustration better than the covariance built on each structure's native contact network (median $r_p=0.34$--$0.52$ versus $0.14$--$0.23$).

\subsection{Fluctuation amplitudes and crystallographic B-factors}

We also compared the residue scores with crystallographic B-factors across 1236 structures. The GNM reproduces the B-factor profile with a median $r_p=0.56$ at both $7.3$ and $12$~\AA{} cutoffs. The B-factor correlations with $F_i^{\mathrm{res}}$ and $M_i^{\mathrm{res}}$ are $0.41$ and $0.35$, respectively, but fall to $0.04$ and $-0.04$ after controlling for WCN and contact number. Thus, neither local frustration nor mismatch coupling is simply a measure of large fluctuation amplitude; their unadjusted association with mobility is largely attributable to burial.

\subsection{Comparison with the anisotropic network model}

\begin{figure}[t]
\includegraphics[width=\textwidth]{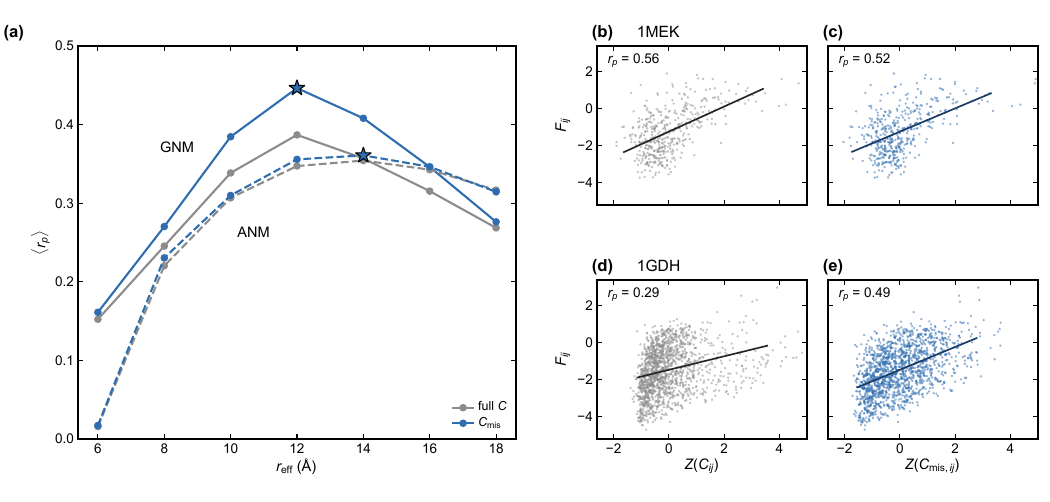}
\caption{Anisotropic network model. (a)~Mean correlation $\langle r_p\rangle$ between the residue-pair covariance and $F_{ij}$ over the 1430 structures against the cutoff, for the GNM (solid) and the ANM (dashed), with the full covariance (grey) and with the two shared modes removed in modular proteins (blue); $Q$ of every protein is taken from its 12-\AA\ GNM network. Stars mark the maxima. (b)--(e)~$F_{ij}$ against the ANM covariance at 14~\AA\ for 1MEK (b,c) and 1GDH (d,e), full covariance (b,d) and with the two slowest modes removed (c,e).}
\label{fig:S6}
\end{figure}

We construct the anisotropic network model (ANM)~\cite{Atilgan2001} on the same extended C$_\alpha$ contact network as the GNM, with uniform springs acting along the interresidue directions. We form the Cartesian covariance from the first $K=50$ nonzero modes and take the trace of each $3\times3$ covariance block as the scalar residue-pair covariance. For the cutoff survey, we use the same $Q$-based mode-removal rule as for the GNM, with $Q$ computed on the 12-\AA{} GNM network. For 1MEK and 1GDH we compare the full resolved covariance with the result of removing the two lowest nonzero modes at 14~\AA{} [Fig.~\ref{fig:S6}(b)--(e)].

\subsection{Permutation baseline for the residue-level correlations}

The residue frustration $F_i^{\mathrm{res}}=\sum_{j\in\mathcal N_i}F_{ij}$ depends on the number of contacts of a residue. Most contacts have negative $F_{ij}$: in the median protein the mean of $F_{ij}$ is $-1.5$ and $F_{ij}<0$ for 89\% of the contacts, so a residue with more contacts accumulates a more negative $F_i^{\mathrm{res}}$. If the $E$ values of $F_{ij}$ of a protein were assigned to its contacts at random, $F_i^{\mathrm{res}}$ would have mean $|\mathcal N_i|\bar F$ and variance $|\mathcal N_i|\sigma_F^2(E-|\mathcal N_i|)/(E-1)$, where $\bar F$ and $\sigma_F^2$ are the mean and variance of $F_{ij}$ over the $E$ contacts, with the variance defined using denominator $E$. Variation in the conditional mean dominates the shuffled profiles, and the contact number would then account for 85\% of the variance of $F_i^{\mathrm{res}}$ in the median protein, against 63\% for the observed $F_i^{\mathrm{res}}$. A residue score that follows packing therefore correlates with $F_i^{\mathrm{res}}$ even if it carries no information on which contacts are frustrated.

We measure this baseline by shuffling $F_{ij}$ among the contacts of each protein. The shuffle keeps the contact network, the contact number of every residue and the values of $F_{ij}$, and removes only their assignment to particular contacts. $F_i^{\mathrm{res}}$ is rebuilt after each shuffle and every correlation of Fig.~\ref{fig:residue}(d) is recomputed with the same shuffles. A score whose correlation with $F_i^{\mathrm{res}}$ comes from contact number alone keeps its correlation after shuffling; a score that follows where the frustrated contacts lie loses part of it. With $\mathrm{WCN}_i$ and $|\mathcal N_i|$ controlled, the contact-number term is removed and the shuffled partial correlations are centred at zero.

\begin{figure}[t]
\includegraphics[width=\textwidth]{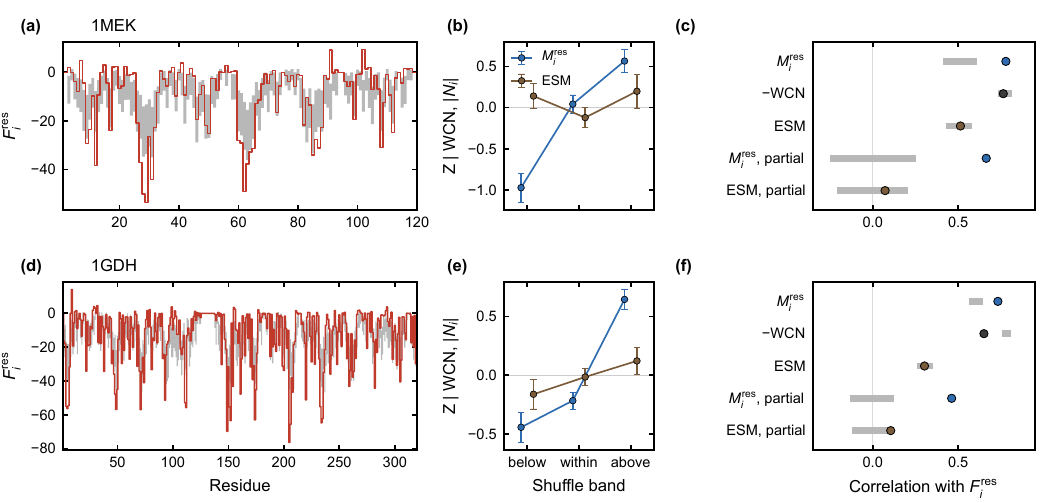}
\caption{Permutation baseline of Fig.~\ref{fig:residue}(d) for 1MEK (a--c) and 1GDH (d--f). $F_{ij}$ is shuffled among the contacts of the protein ($5\times10^3$ shuffles) and $F_i^{\mathrm{res}}$ is rebuilt. (a,d)~Observed $F_i^{\mathrm{res}}$ (red) and the 95\% range of the shuffled profiles (grey). (b,e)~Mean Z-score of $M_i^{\mathrm{res}}$ and of the ESM score at fixed $\mathrm{WCN}_i$ and $|\mathcal N_i|$ for residues whose $F_i^{\mathrm{res}}$ lies below, within or above that range ($\pm$SE). (c,f)~Correlations with $F_i^{\mathrm{res}}$ (circles) and their 95\% ranges over the shuffles (grey); partial: given $\mathrm{WCN}_i$ and $|\mathcal N_i|$.}
\label{fig:S7}
\end{figure}

Figure~\ref{fig:S7} works out the test for 1MEK and 1GDH ($5\times10^3$ shuffles). The shuffled profiles of $F_i^{\mathrm{res}}$ follow the burial pattern of the fold, and the observed profile leaves their 95\% range at 41\% and 47\% of the residues [Fig.~\ref{fig:S7}(a,d)]. The correlation of the ESM score with $F_i^{\mathrm{res}}$ falls within the shuffle interval in both proteins, whereas that of $M_i^{\mathrm{res}}$ ($0.78$ and $0.73$) lies above the shuffled range ($P<10^{-3}$) [Fig.~\ref{fig:S7}(c,f)]. At fixed $\mathrm{WCN}_i$ and $|\mathcal N_i|$, $M_i^{\mathrm{res}}$ is higher at residues whose $F_i^{\mathrm{res}}$ lies above the shuffled range and lower at residues below it, while the ESM score shows no consistent trend [Fig.~\ref{fig:S7}(b,e)].

\begin{figure}[t]
\includegraphics[width=\textwidth]{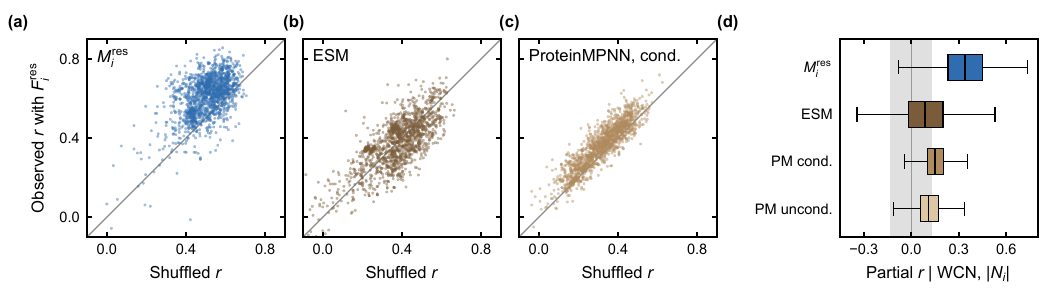}
\caption{Permutation baseline of Fig.~\ref{fig:residue}(d) over the 1430 structures ($10^3$ shuffles per protein). (a)--(c)~Correlation with $F_i^{\mathrm{res}}$ of $M_i^{\mathrm{res}}$, the ESM score and conditional ProteinMPNN against its mean over the shuffles, one point per protein; the line marks equality. (d)~Partial correlation given $\mathrm{WCN}_i$ and $|\mathcal N_i|$ over the proteins (boxes: quartiles and median; whiskers: 1.5 interquartile ranges); grey: typical 95\% range of the shuffled partial correlation of one protein.}
\label{fig:S8}
\end{figure}

Figure~\ref{fig:S8} extends the test to the 1430 structures ($10^3$ shuffles per protein), comparing for every protein the observed correlation with its mean over the shuffles. For the ESM score the proteins scatter about the diagonal (53\% above it): its raw correlation with $F_i^{\mathrm{res}}$ is close to the contact-preserving shuffle baseline. Conditional ProteinMPNN lies slightly above the diagonal (85\% of proteins, median excess $0.05$), and $M_i^{\mathrm{res}}$ lies above it in 88\% of the proteins with a median excess of $0.10$ [Fig.~\ref{fig:S8}(a--c)]. With $\mathrm{WCN}_i$ and $|\mathcal N_i|$ controlled, the median partial correlation is $0.34$ for $M_i^{\mathrm{res}}$, above the 97.5\% shuffle quantile in 90\% of the proteins, and $0.09$, $0.15$ and $0.11$ for ESM and conditional and unconditional ProteinMPNN [Fig.~\ref{fig:S8}(d)]. The residue classes of Fig.~\ref{fig:S7}(b,e) behave in the same way across the survey: at fixed $\mathrm{WCN}_i$ and $|\mathcal N_i|$, the mean Z-score of $M_i^{\mathrm{res}}$ is $+0.39$ at residues above the shuffled range and $-0.43$ at residues below it, with the higher value above the range in 98\% of the proteins.

\subsection{Residues at which the two scores disagree}

\begin{figure}[t]
\includegraphics[width=\textwidth]{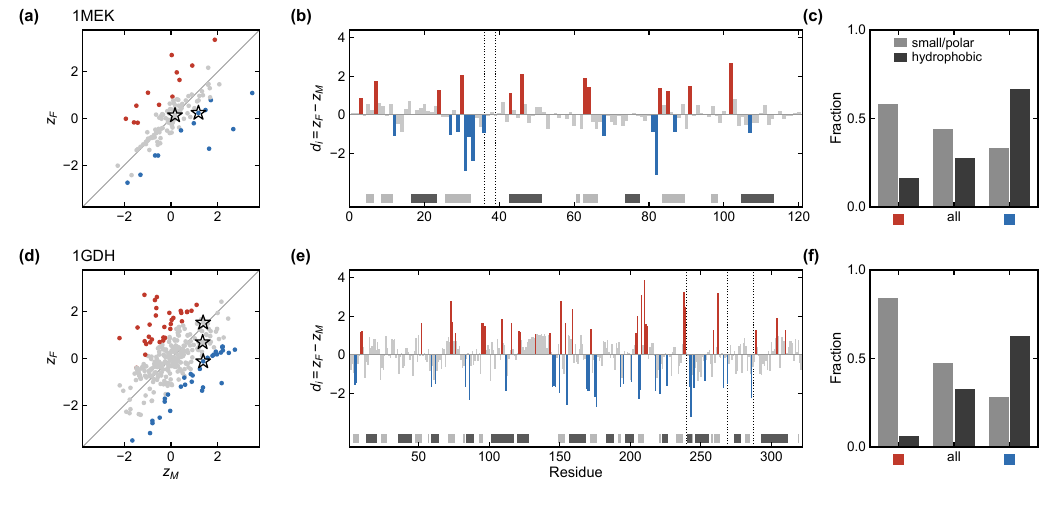}
\caption{Residues at which the two scores disagree in 1MEK (a--c) and 1GDH (d--f). $z_F$ and $z_M$: residuals of $F_i^{\mathrm{res}}$ and $M_i^{\mathrm{res}}$ given $\mathrm{WCN}_i$ and $|\mathcal N_i|$, Z-scored. Red and blue: the 10\% of residues with the largest and the smallest $d_i=z_F-z_M$. (a,d)~$z_F$ against $z_M$; stars: active-site residues (Cys36 and Cys39 of 1MEK; Arg240, Glu269 and His287 of 1GDH). (b,e)~$d_i$ along the sequence; dotted lines: active-site residues; bottom strip: helices (dark grey) and strands (light grey). (c,f)~Fractions of the listed small or polar residues (G, A, S, T, P, N, D) and hydrophobic residues (F, I, L, M, V, W, Y, C) in the red group, among all residues and in the blue group.}
\label{fig:S9}
\end{figure}

For each of 1MEK and 1GDH, we regress $F_i^{\mathrm{res}}$ and $M_i^{\mathrm{res}}$ on $\mathrm{WCN}_i$ and $|\mathcal N_i|$ and compute the difference $d_i=z_F-z_M$ between the Z-scored residuals. The upper and lower 10\% of $d_i$ define the red and blue groups, respectively [Fig.~\ref{fig:S9}(a,d)]. In both proteins, the small or polar residues listed in the caption are more frequent in the red group than in the full sequence, and the listed hydrophobic residues are more frequent in the blue group [Fig.~\ref{fig:S9}(c,f)]. The red group includes Gly154 and Gly159 in the NAD-binding loop of 1GDH. The blue group includes the catalytic residues Cys36 in 1MEK and Glu269 in 1GDH. The other marked active-site residues fall between the two groups [Fig.~\ref{fig:S9}(a,b,d,e)]. These cases motivate examining score differences at annotated catalytic and allosteric sites across proteins.

\end{document}